\documentclass[11pt,twoside,a4paper,cmspaper,final,collab]{cms-tdr}
\def\svnVersion{ffd99dd-D}\def\svnDate{2026/11/25}\def\cmsCernNoTag{CERN-EP-2026-264}\def\cmsCernDate{\today}\def\cmsMessage{Submitted to Physical Review D}
\begin{document}\cmsNoteHeader{EXO-24-027}

\newcommand{\fxfx}{{\textsc{FxFx}}\xspace}
\newcommand{\PNET}{{\textsc{ParticleNet}}\xspace}

\newcommand{\mSD}{\ensuremath{m_{\text{SD}}}\xspace}
\newcommand{\abseta}{\ensuremath{\abs{\eta}}\xspace}
\newcommand{\gq}{\ensuremath{g_{\PQq}}\xspace}

\newcommand{\TFMC}{\ensuremath{T_\text{MC}}\xspace}
\newcommand{\TFres}{\ensuremath{T_\text{res}}\xspace}
\newcommand{\Npass}{\ensuremath{N_\text{SR}}\xspace}

\newcommand{\PNsig}{\ensuremath{p_{\text{sig}}}\xspace}
\newcommand{\PNqq}{\ensuremath{P_{\PQq\PAQq}}\xspace}
\newcommand{\PNcc}{\ensuremath{P_{\PQc\PAQc}}\xspace}
\newcommand{\PNbb}{\ensuremath{P_{\PQb\PAQb}}\xspace}
\newcommand{\PNqcd}{\ensuremath{P_{\text{QCD}}}\xspace}

\newcommand{\gammajets}{\ensuremath{\PGg+\text{jets}}\xspace}
\newcommand{\Zjets}{\ensuremath{\PW/\PZ+\text{jets}}\xspace}
\newcommand{\Wgamma}{\ensuremath{\PW+\PGg}\xspace}
\newcommand{\Zgamma}{\ensuremath{\PZ+\PGg}\xspace}
\newcommand{\WZgamma}{\ensuremath{\PW/\PZ+\PGg}\xspace}

\cmsNoteHeader{EXO-24-027}
\title{Search for low-mass resonances decaying into a quark-antiquark pair produced with an initial-state radiation photon in proton-proton collisions at
\texorpdfstring{$\sqrt{s}=13\TeV$}{sqrt(s) = 13 TeV}}

\date{\today}

\abstract{A search for low-mass resonances decaying into a quark-antiquark pair in the mass range of 10 to 150\GeV is presented. This search uses proton-proton collision data at $\sqrt{s}=13\TeV$, collected with the CMS detector at the LHC in 2016--2018, corresponding to an integrated luminosity of 138\fbinv. The analysis strategy makes use of an initial-state radiation photon recoiling against the resonance. As a result, the resonance is produced with high transverse momentum, and the quark-antiquark decay products are reconstructed as a single large-radius jet with an internal two-pronged structure. A graph neural network is used to distinguish such jets from the background. The results are interpreted in the context of a spin-1 leptophobic \PZpr boson. No significant excess above the standard model background prediction is observed in the jet mass spectrum for this signature. Upper limits at 95\% confidence level are set on the coupling strength of the \PZpr boson to quark-antiquark pairs, ranging from 0.06 to 0.26 (0.08 to 0.22 expected). This represents the most sensitive search to date in the mass range of 10 to 50\GeV for resonances decaying to quark-antiquark pairs.}

\hypersetup{
pdfauthor={CMS Collaboration},
pdftitle={Search for low-mass resonances decaying into a quark-antiquark pair produced with an initial-state radiation photon in proton-proton collisions at sqrt(s)=13 TeV},
pdfsubject={CMS},
pdfkeywords={CMS, dijet resonances, boosted jets, ParticleNet}}

\maketitle 

\section{Introduction}
\label{sec:introduction}
New resonances coupled to quark-antiquark pairs ($\PQq\PAQq$) are common signatures in theories beyond the standard 
model (BSM), such as dark-sector mediators decaying to quarks~\cite{cmscollaboration2024darksectorsearchescms} or 
additional \PWpr or \PZpr bosons as extensions of the electroweak gauge sector. A spin-1 leptophobic \PZpr boson is often considered in searches for such signatures, where its coupling to standard model (SM) quarks (\gq) is characterized by the Lagrangian $\mathcal{L} \ni \gq \PZpr_{\mu}\PAQq \gamma^\mu \PQq$~\cite{Dobrescu_2013, boveia2016recommendationspresentinglhcsearches}. The 
leptophobic nature of the \PZpr boson is assumed because of tight constraints on its leptonic coupling set by 
previous searches~\cite{leptonCMS_2021, leptonATLAS_2019}.

Dijet searches for such BSM particles at hadron colliders were first performed at UA1~\cite{UA1} and UA2~\cite{UA2} at the CERN Sp$\overline{\text{p}}$S. 
The CDF~\cite{PhysRevD.79.112002} and D0~\cite{Abazov_2004} experiments at the Fermilab Tevatron brought sensitivity to higher-mass resonances, 
and pursued further by the CMS and ATLAS experiments at the CERN LHC~\cite{CMS:2019mcu, ATLAS:2019fgd, CMS:2019gwf}. 
Meanwhile, the low-mass region is relatively unexplored. 
The main challenge is that events with low-mass dijet resonances 
are unlikely to pass the high trigger thresholds imposed to mitigate the large SM backgrounds.  
The background primarily consists of events containing multiple jets produced through the strong interaction, 
referred to as quantum chromodynamics (QCD) multijet events. 
The strategy used to overcome this challenge has been to search for events where 
the resonance is produced alongside an energetic initial-state radiation (ISR) jet or photon~\cite{CMS:2019xai,ATLAS:2024bms}. Because of the recoil against 
the ISR particle, the resonance has large transverse momentum (\pt) relative to its mass.
As a result, the resonance decay products are collimated in the detector and are reconstructed in a single two-pronged jet. 
The ISR requirement reduces the cross section of the signal process, but also reduces the background rate to levels compatible with the limited trigger bandwidth, allowing the experiment to probe low-mass resonances that would otherwise not be included in the recorded data. 

\begin{figure*}[htp]
\centering
\includegraphics[width=0.3\textwidth]{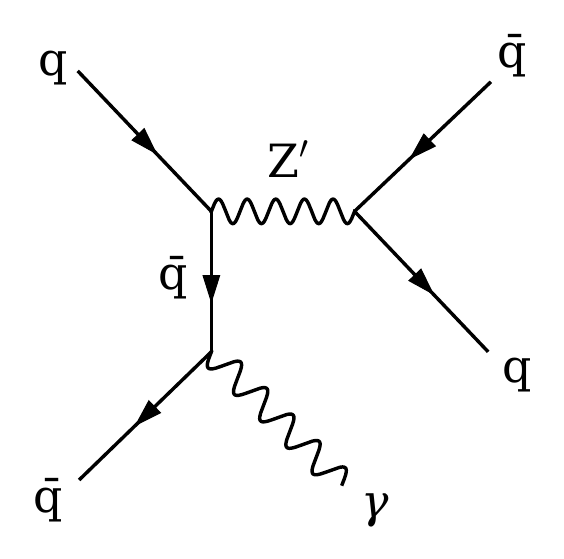}
\includegraphics[width=0.3\textwidth]{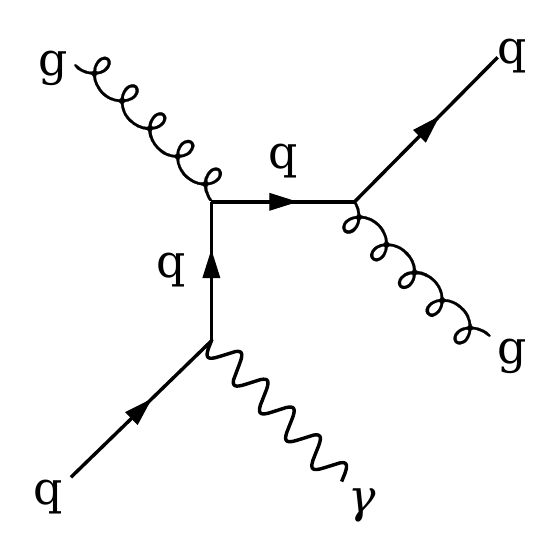}
\includegraphics[width=0.3\textwidth]{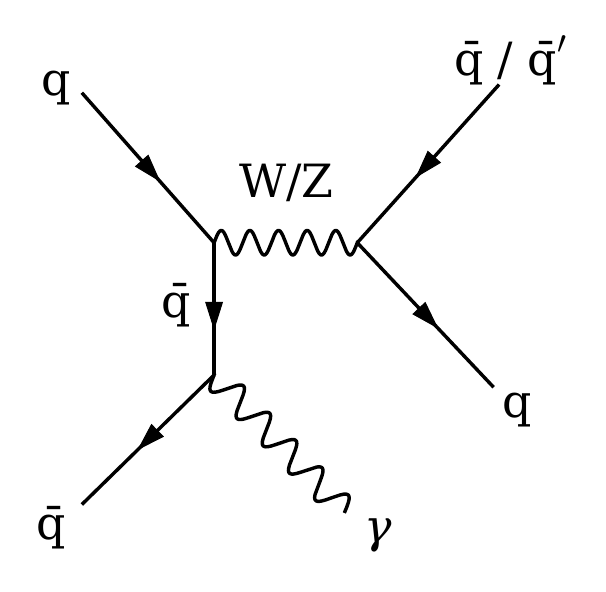}
\caption{Representative leading-order Feynman diagrams for models used in this analysis: production of a \PZpr boson in association with an ISR photon and decay to $\PQq\PAQq$ (left), the nonresonant \gammajets background of 
multijet QCD events produced in association with a high-\pt photon (center), and the primary 
resonant background, \WZgamma (right).}
\label{fig:feynman}
\end{figure*}

The analysis presented here is focused on events produced with ISR photons.
The leading-order (LO) Feynman diagram for this process is shown in Fig.~\ref{fig:feynman} (left). 
A similar search for a Lorentz-boosted \PZpr boson produced with an ISR photon and decaying to a two-pronged jet 
was performed by the CMS Collaboration using data from 2016, corresponding to an integrated luminosity of 36\fbinv~\cite{CMS:2019xai}. The ATLAS Collaboration has performed similar searches~\cite{ATLAS:2024bms,Aaboud_2019}, 
targeting a higher mass and \pt range. The CMS Collaboration, using similar experimental 
techniques, also searched for \PZpr boson production with ISR jets~\cite{CMS-EXO-24-007}. While these searches set strict 
limits on $\PQq\PAQq$ resonant production, these do not reach as low a mass range as in Ref.~\cite{CMS:2019xai} and the current analysis which supersedes it.

The present search uses the LHC proton-proton ($\Pp\Pp$) collision data set collected in 2016--2018 with the CMS detector at $\sqrt{s}=13\TeV$, 
corresponding to an integrated luminosity of 138\fbinv. The analysis is performed by examining the jet mass spectrum, 
looking for a localized excess above the SM background prediction. Events with a high-\pt photon recoiling 
against a large-radius jet are selected. These events are then categorized into a signal region (SR) and control region (CR) based on the 
output of a machine-learning algorithm. 
The SR is enriched in signal events, while the CR is used to model the nonresonant background, which primarily consists of SM QCD multijet production in association with a high-\pt photon (\gammajets).
A representative Feynman diagram for \gammajets production is shown in Fig.~\ref{fig:feynman} (center).
The SM processes \Wgamma and \Zgamma, shown in Fig.~\ref{fig:feynman} (right), appear in the signal-enriched region as resonances in the jet mass spectrum. Given its large cross section, the SM \ttbar process can also contribute if a top quark decays to an electron, misidentified as a photon, in the final state, and the other top quark decays to jets, resulting in a peaking background near the \PW boson mass.
These resonant backgrounds are modeled by simulation, with corrections derived from dedicated CRs.

The increased integrated luminosity, the 
implementation of an improved trigger, and the use of the machine-learning tagging algorithm contribute to the improved sensitivity 
in comparison to the analysis in Ref.~\cite{CMS:2019xai}, which is based on an energy correlation function 
$N^2_{\text{DDT}}$~\cite{DDT}. 

This paper describes the CMS detector (Section~\ref{sec:detector}), the data and simulated samples used (Section~\ref{sec:data_mc}), and the event reconstruction procedure (Section~\ref{sec:reconstruction}). It then outlines the event selection (Section~\ref{sec:selection}), the background modeling and fitting strategy (Section~\ref{sec:estimate}), the corrections extracted from a CR targeting \ttbar events (Section~\ref{sec:ttbar_cr}), and the evaluation of systematic uncertainties (Section~\ref{sec:systematic}). The results are subsequently presented (Section~\ref{sec:results}), followed by a summary of the paper (Section~\ref{sec:summary}). Tabulated results are provided in the corresponding HEPData record~\cite{hepdata}.

\section{The CMS detector}
\label{sec:detector}
The CMS apparatus~\cite{CMS:2008xjf,CMS:2023gfb} is a multipurpose, nearly hermetic detector, designed to trigger 
on~\cite{CMS:2020cmk,CMS:2016ngn,CMS:2024aqx} and identify electrons, muons, photons, and (charged and neutral) 
hadrons~\cite{CMS:2020uim,CMS:2018rym,CMS:2014pgm}. Its central feature is a superconducting solenoid of 6\unit{m} 
internal diameter, providing a magnetic field of 3.8\unit{T}. Within the solenoid volume are a silicon pixel and strip 
tracker, a lead tungstate crystal electromagnetic calorimeter (ECAL), and a brass and scintillator hadron calorimeter 
(HCAL), each composed of a barrel and two endcap sections. Forward calorimeters extend the pseudorapidity ($\eta$) coverage 
provided by the barrel and endcap detectors. Muons are reconstructed using gas-ionization detectors embedded in the 
steel flux-return yoke outside the solenoid. More detailed descriptions of the CMS detector, together with a definition 
of the coordinate system used and the relevant kinematic variables, can be found in 
Refs.~\cite{CMS:2008xjf,CMS:2023gfb}.

Events of interest are selected using a two-tiered trigger system. The first level (L1), composed of custom hardware 
processors, uses information from the calorimeters and muon detectors to select events at a rate of around 
100\unit{kHz} within a fixed latency of 4\mus~\cite{CMS:2020cmk}. The second level, known as the high-level trigger 
(HLT), consists of a farm of processors running a version of the full event reconstruction software optimized for fast 
processing, and reduces the event rate to a few kHz before data storage~\cite{CMS:2016ngn,CMS:2024aqx}.

\section{Data and simulation}
\label{sec:data_mc}

The data are analyzed separately in three data-taking periods: 2016 (36\fbinv), 2017 (42\fbinv), 
and 2018 (60\fbinv). In 2016 and 2017, the single-photon HLT triggers required the presence of a photon with minimum \pt thresholds of 175 and 200\GeV, 
respectively. In 2018, a new single-photon trigger with a \pt threshold of 110\GeV 
was introduced, with stricter requirements on the photon isolation and \abseta. 
This lower \pt threshold significantly improves the sensitivity to low-mass resonances compared to previous analyses.

Monte Carlo (MC) simulation is used to model signal and background processes relevant to the analysis. The samples 
are generated using \MGvATNLO~2.6.5~\cite{Alwall_2014}, while \PYTHIA~8.230~\cite{Sj_strand_2015} with the CP5 tune~\cite{2020:CP5} is used for parton showering and hadronization. The events are processed through a \GEANTfour 
simulation of the CMS detector~\cite{Agostinelli:2002hh}. For events generated at LO, jets from 
the matrix element calculations are matched to those from the parton shower using the MLM procedure~\cite{Alwall_2007}, while events generated 
at next-to-LO (NLO) use the \fxfx merging procedure~\cite{Frederix_2012}. All samples used in this analysis use 
the NNPDF3.1 parton distribution function set at next-to-NLO (NNLO) accuracy~\cite{nnpdf31}. The effect of extra $\Pp\Pp$ interactions 
in the same or adjacent bunch crossings (pileup) is incorporated in the simulation, with the mean number of additional 
interactions weighted to match that observed in data.

Signal samples are generated at LO with up to two additional jets using \MGvATNLO with
\textsc{MadSpin}~\cite{Artoisenet_2013} to describe the resonance decay. The coupling constant to quarks is set to a nominal 
value of $\gq = 1/4$, resulting in a \PZpr boson width well below the resolution of the detector. The \PZpr boson is assumed to 
couple equally to all quark flavors, and the coupling to leptons is set to zero.
Simulated signals are generated for resonance masses of 10, 20, 25, 50, 75, 100, 125, and 150\GeV.

The \Wgamma, \Zgamma, and \ttbar background samples are modeled at NLO with up to two additional partons in the matrix element calculations using \MGvATNLO. The 
\Wgamma and \Zgamma cross sections are corrected to NLO in the electroweak coupling using a perturbative expansion, as functions 
of the generator-level boson \pt~\cite{Lindert_2017}. The \ttbar cross section is taken from an NNLO+NNLL (next-to-next-to-leading logarithmic)
computation~\cite{Czakon_2013}.
Finally, while the \gammajets background estimate is derived from data, simulated samples are used to optimize the analysis, and are generated using \MGvATNLO at NLO with up to two additional partons.

\section{Event reconstruction}
\label{sec:reconstruction}

The particle-flow algorithm~\cite{CMS:2017yfk} aims to reconstruct and identify each individual particle in an event, 
with an optimized combination of information from the various elements of the CMS detector. Particles are identified as 
muons, electrons, photons, and charged or neutral hadrons. The energy of photons is obtained from the ECAL measurement. The 
energy of electrons is determined from a combination of the electron momentum at the primary interaction vertex as 
determined by the tracker, the energy of the corresponding ECAL cluster, and the energy sum of all bremsstrahlung 
photons spatially compatible with originating from the electron track. The energy of muons is obtained from the 
curvature of the corresponding track. The energy of charged hadrons is determined from a combination of their momentum 
measured in the tracker and the matching ECAL and HCAL energy deposits, corrected for the response function of the 
calorimeters to hadronic showers. Finally, the energy of neutral hadrons is obtained from the corresponding corrected 
ECAL and HCAL energies.

The reconstructed particles are clustered into jets using the anti-\kt algorithm with distance parameters of 0.4 (AK4 jets) and 0.8 (AK8 jets)~\cite{Cacciari:2008gp,Cacciari:2011ma}.
The boosted resonance candidates correspond to AK8 jets, which are reconstructed with a minimum \pt of 100\GeV.
Jet momentum is determined as the vector sum of all particle momenta in the jet. Pileup interactions can contribute additional tracks and calorimetric energy depositions, increasing the apparent jet momentum. 
The pileup-per-particle identification algorithm (PUPPI)~\cite{CMS:2020ebo,Bertolini:2014bba} is used to mitigate the effect of pileup. 
Jet energy corrections are derived from simulation studies so that the average 
measured energy of jets matches what is known to be produced in the simulation. In situ measurements of the momentum 
balance in dijet, \gammajets, \Zjets, and multijet events are used to determine any residual 
differences between the jet energy scale (JES) in data and in simulation, and appropriate corrections are 
made~\cite{CMS:2016lmd}. Additional selection criteria are applied to each jet to remove those potentially dominated by 
instrumental effects or reconstruction failures~\cite{JetID}.

The missing transverse momentum vector, \ptvecmiss, is computed as the negative vector sum of the \pt sum of 
all reconstructed particles in an event, and its magnitude is denoted as \ptmiss~\cite{CMS:2019ctu}. The \ptvecmiss is 
modified to account for corrections to the energy scale of the reconstructed jets in the event.        

\begin{figure*}[htp]
\centering
\includegraphics[width=0.95\textwidth]{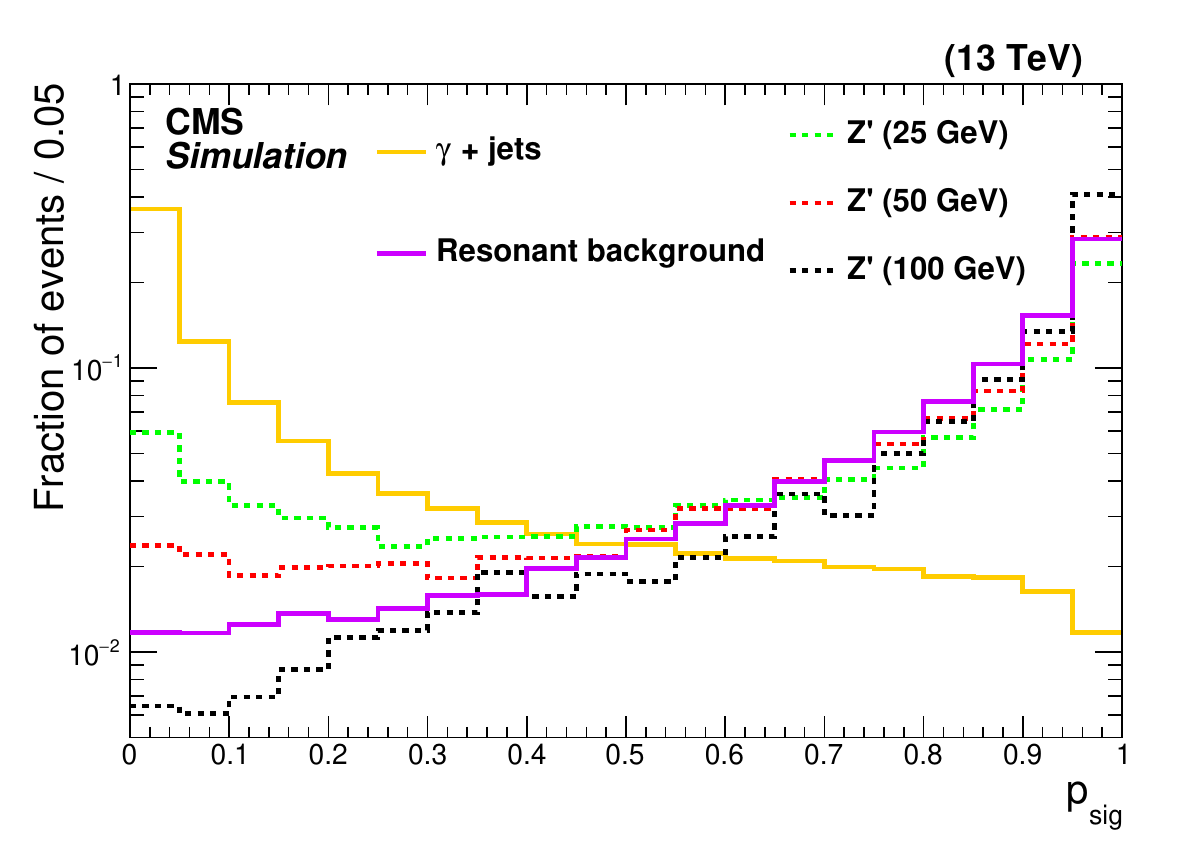}
\caption{The \PNsig scores for simulated background events, including \gammajets (yellow), resonant background (\Wgamma, \Zgamma, and \ttbar) (purple), and 
representative \PZpr signal events with masses of 25 (green), 50 (red), and 100 (black)\GeV.  The primary nonresonant 
background process, \gammajets, peaks at a value of 0, while the resonant backgrounds and the \PZpr signal processes peak closer to 1. The reconstructed AK8 jet for the resonant background and \PZpr signal samples are spatially matched to a generator-level boson. The integral of each distribution has been normalized to unity.}
\label{fig:PN_sig}
\end{figure*}

The jet mass is calculated using the soft-drop mass (\mSD) algorithm with $\beta=0$ and $z_{\text{cut}}<0.1$~\cite{Larkoski:2014wba}, which removes soft and wide-angle radiation from the jet mass calculation.
The \PNET jet tagging algorithm~\cite{Qu_2020} is used to distinguish signal resonances from the 
dominant QCD background. It is a dynamic graph convolutional neural network trained on 
jets, treating particles inside the jets as unordered sets. The tagger is trained using 
simulated events, including a signal set of boosted \PZpr bosons decaying to quark pairs and a background set of QCD multijet events. 
The tagger is decorrelated from jet mass and \pt by training on signal events with a wide range of \PZpr boson masses, 15--250\GeV~\cite{CMS-DP-2020-002}. 
To distinguish two-pronged signal jets from background, the tagger classifies jets into four categories: light-quark (\PQu, \PQd, \PQs) pairs, charm quark (\PQc) pairs, bottom quark pairs (\PQb), and the QCD background. The scores are denoted \PNqq, \PNcc, \PNbb, and \PNqcd, respectively, which range from 0 to 1 and sum to 1. 
These scores are used to create a signal vs. background discriminator, \PNsig, defined as:
\begin{equation}
\PNsig = \frac{\PNqq + \PNcc + \PNbb}{\PNqq + \PNcc + \PNbb + \PNqcd}.
\label{eq:PN}
\end{equation}
The \PNsig distribution peaks at 0 for QCD jets and 1 for jets originating from boosted 
quark pairs, as shown in Fig.~\ref{fig:PN_sig}, which shows the \PNsig distributions for simulated \gammajets, resonant background (\Wgamma, \Zgamma, and \ttbar), and representative \PZpr signal events. 
In this figure for the resonant background and \PZpr signal samples, the reconstructed AK8 jets are spatially matched to a generator-level boson decay to show specifically how two-pronged jets are distinguished from QCD jets.

\section{Event selection}
\label{sec:selection}

Offline, events must have a photon with \pt greater than 200, 220, and 120\GeV for 2016, 2017, and 2018 data sets, respectively, 
where the thresholds are chosen to ensure that the trigger is fully efficient.  
Photons must be located within the barrel of the ECAL ($\abseta<1.44$), as well as the pass photon identification
criteria corresponding to the tight working point of Ref.~\cite{CMS:2020uim}. Additionally, events must have an AK8 jet that passes the same minimum 
\pt threshold requirements as the photon for a given data-taking period, passes jet identification 
criteria~\cite{JetID}, has $\abseta<2.4$, and is separated from the highest \pt photon by $\DR>2.2$, where \DR is the distance 
in the $\eta$-$\phi$ plane. The AK8 jet must satisfy $-7<\rho<-2$, where $\rho=\ln(\mSD^2/\pt^2)$. 
The lower threshold ensures that the \PZpr boson has a sufficient boost for the two subjets to collimate well within the jet boundaries, 
and the upper threshold avoids regions where nonperturbative effects are significant~\cite{ATLASrho}.

To reduce background contributions from \ttbar production, events are vetoed if they have $\ptmiss>75\GeV$ or contain an additional \PQb-tagged AK4 jet. 
Specifically, events are vetoed if they have an AK4 jet with $\pt>30\GeV$, located outside the AK8 jet cone, 
and passing the loose working point of the \textsc{DeepJet} \PQb tagging algorithm~\cite{BTV-16-002,Bols:2020bkb,CMS-DP-2023-005}. 

Events passing all criteria are then separated into the SR and CR based 
on whether the AK8 jet passes or fails the \PNsig selection criteria. The SR (CR) requires $\PNsig>0.95$ 
($<0.95$) for all data-taking periods. This working point was chosen to maximize the expected signal significance based 
on simulation studies. Both SR and CR are used in the background estimation.

The events are analyzed in four categories for each data-taking period, based on jet \pt. 
The \pt boundaries are chosen separately for each data-taking period, such that the categories have approximately equal data yields. This is done to reduce dependence on the \pt spectrum of the background, and maximize the expected sensitivity to the signal.
The \pt bin boundaries are 200, 240, 275, 330, and 700\GeV for the 2016 data-taking period; 220, 260, 300, 360, and 700\GeV for 2017; and 120, 160, 200, 255, and 700\GeV for 2018. 
In total, the SR and CR are each divided into 12 \mSD distributions, corresponding to four \pt bins for each of the three data-taking periods. 

A summary of all selection criteria applied is shown in Table~\ref{tab:selection_summary}.

\begin{table}[htb]
\centering
\topcaption{Summary of event selection criteria applied.}
\label{tab:selection_summary}
\begin{scotch}{l c c c}
Selection criteria & 2016 & 2017 & 2018 \\
\hline
\PGg \pt [{\GeVns}] & ${>}200$ & ${>}220$ & ${>}120$ \\
\PGg \abseta & \multicolumn{3}{c}{${<}1.44$} \\
\PGg identification & \multicolumn{3}{c}{Tight~\cite{CMS:2020uim}}  \\
Jet \pt [{\GeVns}] & ${>}200$ & ${>}220$ & ${>}120$ \\
Jet \abseta & \multicolumn{3}{c}{${<}2.4$} \\
$\Delta R$(\PGg,jet) & \multicolumn{3}{c}{${>}2.2$}  \\
Jet $\rho$ & \multicolumn{3}{c}{$-7<\rho<-2$} \\
Jet identification & \multicolumn{3}{c}{Tight~\cite{JetID}}  \\
\ptmiss [{\GeVns}]& \multicolumn{3}{c}{${<}75$}  \\
AK4 \PQb jets outside AK8 jet cone & \multicolumn{3}{c}{None}  \\
\PNsig SR (CR) & \multicolumn{3}{c}{${>}0.95$ (${<}0.95$)} \\
\end{scotch}
\end{table}

\section{Background estimate}
\label{sec:estimate}
This analysis searches for a localized excess in the \mSD spectrum in the data above the SM background. The primary 
background is the \gammajets process, and is estimated from CRs in data. Additional resonant SM background processes from 
\Wgamma, \Zgamma, and \ttbar production are taken from simulation with corrections obtained from a dedicated CR in data.

The nonresonant \gammajets background in the SR is estimated from data using the 
CR. The shape of this background in the SR is taken from the CR, \ie, events failing the \PNsig requirement,
modified by the product of two transfer factors, which are parameterized as polynomials in jet \pt and $\rho$. 
Jet $\rho$ is used instead of \mSD because it is less correlated with \pt. The parameters of the transfer factors are 
determined by a fit performed simultaneously in all data-taking periods in the SR and CR.
In a given bin, $i$, with the barycenter $\pt^i$ and $\rho^i$, the estimated number of \gammajets background events in the SR, $\Npass^i$, is calculated according to:
\begin{equation}
N_{\text{SR}}^i =  N_{\text{CR}}^{\text{data},i} \; R_{\text{SR/CR}}^{\text{MC}} \; \TFMC(\pt^i,\rho^i) \; \TFres(\pt^i,\rho^i),
\end{equation}
where $N_{\text{CR}}^{\text{data},i}$ is the number of events in data that fail the \PNsig selection and
$R_{\text{SR/CR}}^{\text{MC}}$ is the overall ratio of \gammajets events in simulation that pass the \PNsig selection to those that fail the selection.
The first transfer function, $\TFMC(\rho,\pt)$, relates the shape differences in simulation between events passing and failing the 
\PNsig selection, accounting for small sculpting effects of \PNsig observed in simulation. 
The second transfer function, $\TFres(\rho, \pt)$ accounts for the residual shape differences between data and simulation. 
Both $\TFMC(\rho, \pt)$ and $\TFres(\rho, \pt)$ are parameterized as Bernstein polynomials, the orders of 
which are determined by a Fisher $F$-test~\cite{FTest}. 

The polynomial order for \TFMC is set to $(3,3)$ for 2016 and 2017, and $(4,4)$ for 2018 data-taking periods. 
The parameters of \TFMC are first obtained from a fit to \gammajets simulated data; in the signal extraction, the parameters are bound to these fitted values and their corresponding uncertainties within Gaussian constraints.
For \TFres, the polynomial order is set to $(2,3)$ for 2016 and $(2,4)$ for 2017 and 2018 data-taking periods.
The parameters of \TFres are unconstrained for the signal extraction for the fit.

The estimates of the resonant backgrounds for \ttbar, \Wgamma, and \Zgamma are taken from simulation. 
Corrections to the simulated resonance jet mass scale (JMS), jet mass resolution (JMR), and the efficiency of \PNsig are 
derived from a CR targeting $\PW\to\PQq\PAQq$ jets in \ttbar events, as described in 
Section~\ref{sec:ttbar_cr}. 

\begin{figure*}[htp]
\centering
\includegraphics[width=0.95\textwidth]{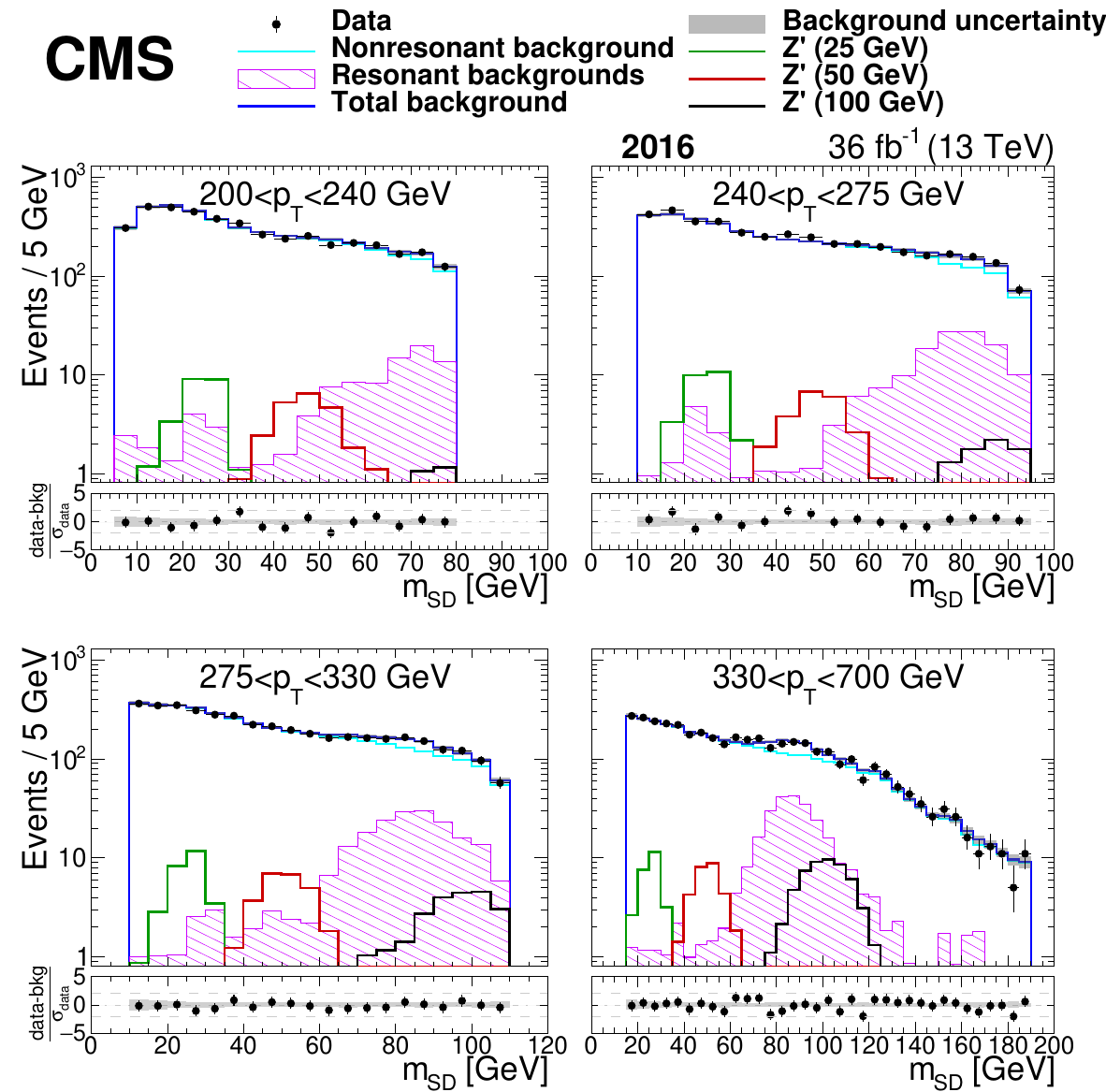}
\caption{Jet \mSD distributions fitted using a background-only hypothesis for 2016. 
Left to right, upper to lower: jet \pt in the ranges 200--240, 240--275, 275--330, and 330--700\GeV. 
The data (black dots), nonresonant background (cyan), resonant backgrounds (purple), and total background (blue) are shown. 
Representative signals for \PZpr boson masses of 25, 50, and 100\GeV are also shown, scaled to their fitted yields in the signal-plus-background fit. 
The lower panels show the residual difference between data and the total background, divided by the statistical uncertainty of data, and the gray band represents the background uncertainty divided by the data statistical uncertainty.
Because of the jet $\rho$ selection applied, high masses are restricted in the lower jet \pt bins, 
leading to no events above a certain mass value in a given jet \pt bin.}
\label{fig:background_2016}
\end{figure*}

\begin{figure*}[htp]
\centering
\includegraphics[width=0.95\textwidth]{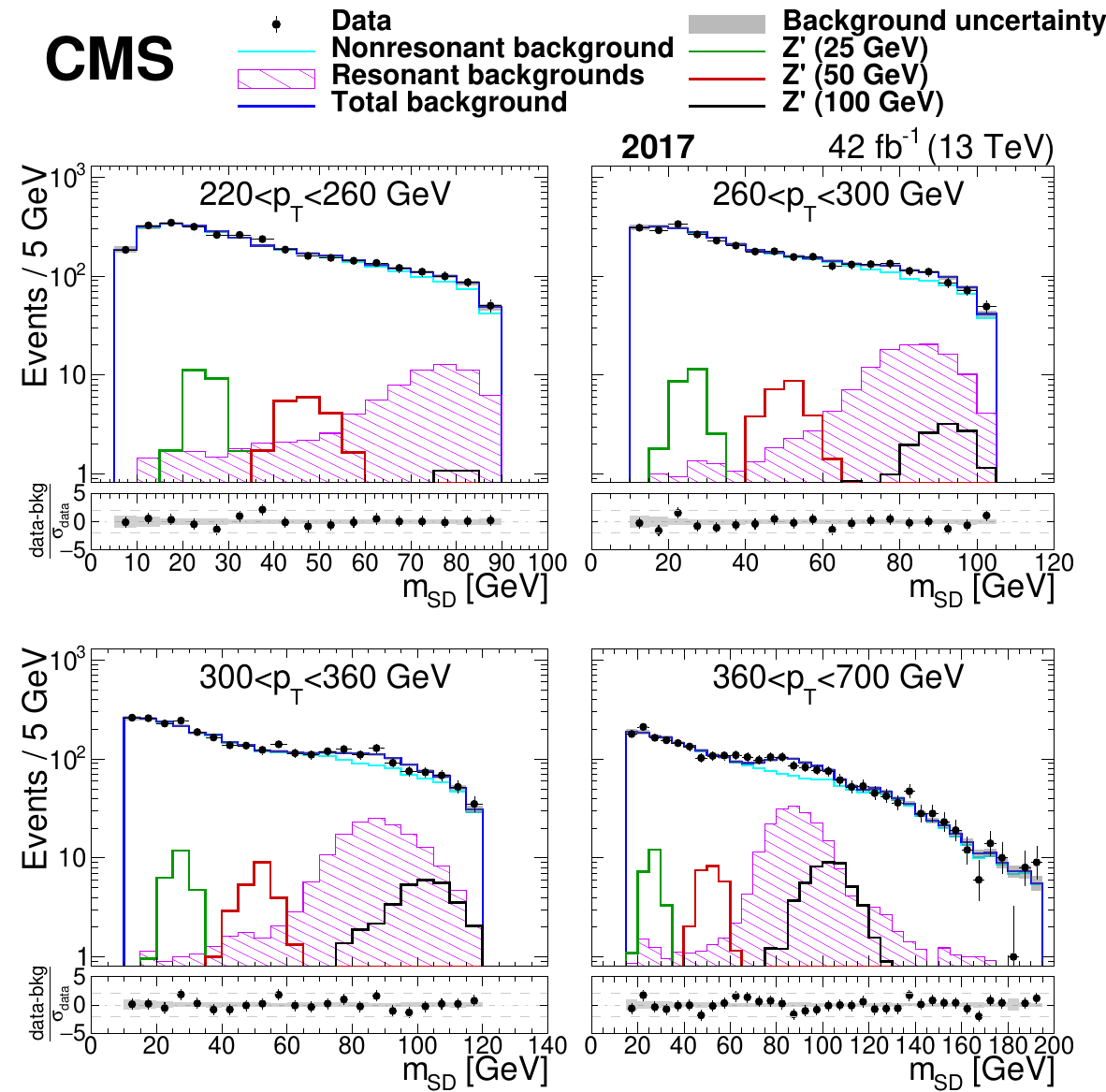}
\caption{Jet \mSD distributions fitted using a background-only hypothesis for 2017. 
Left to right, upper to lower: jet \pt in the ranges 220--260, 260--300, 300--360, and 360--700\GeV.
Notations as in Fig.~\ref{fig:background_2016}.}
\label{fig:background_2017}
\end{figure*}

\begin{figure*}[htp]
\centering
\includegraphics[width=0.95\textwidth]{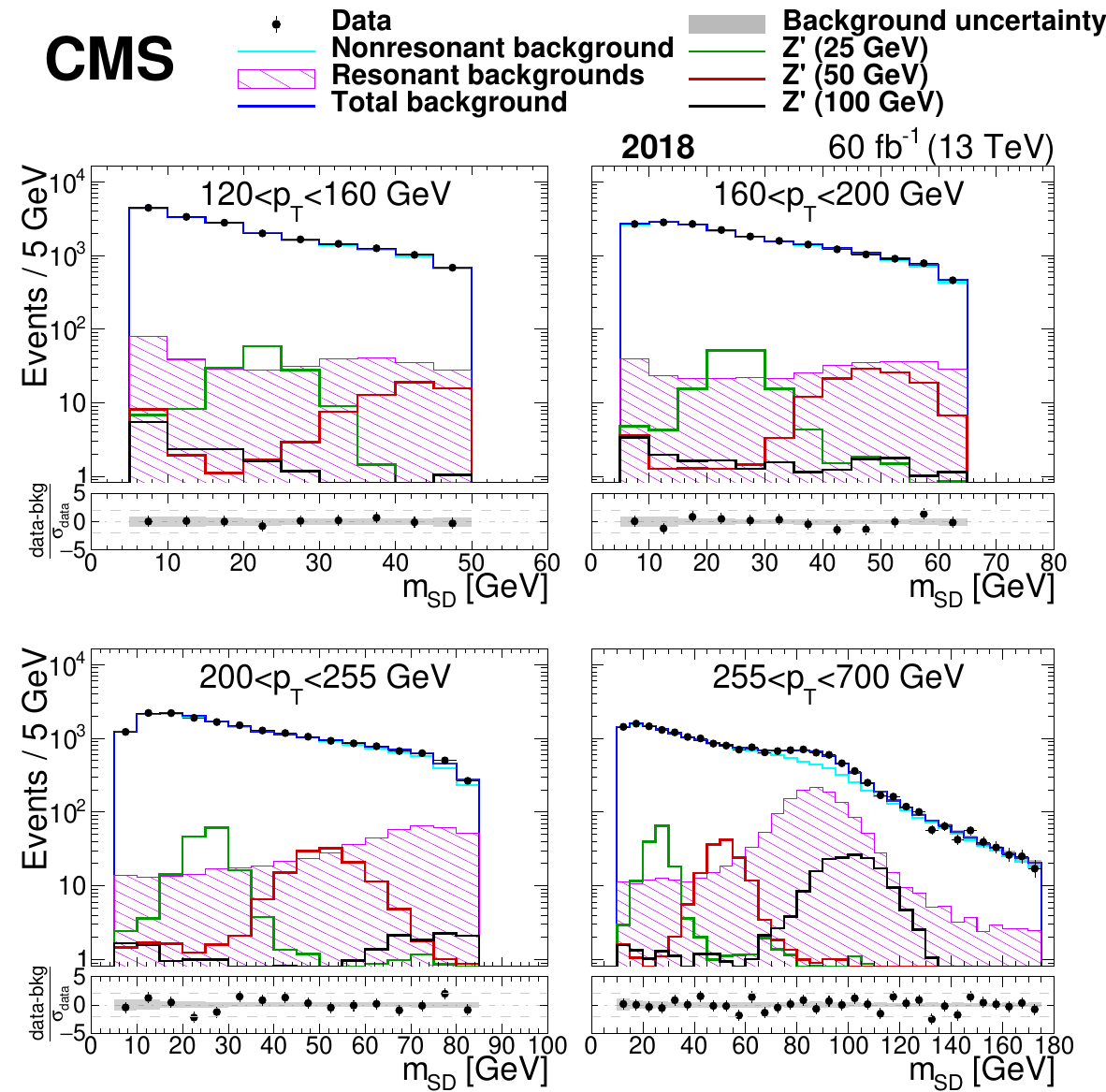}
\caption{Jet \mSD distributions fitted using a background-only hypothesis for 2018. 
Left to right, upper to lower: jet \pt in the ranges 120--160, 160--200, 200--255, and 255--700\GeV. 
Notations as in Fig.~\ref{fig:background_2016}.}
\label{fig:background_2018}
\end{figure*}

The background fit uses the CMS statistical analysis tool \textsc{Combine}~\cite{CMS:2024onh} based on the 
\textsc{RooFit}~\cite{Verkerke:2003ir} and \textsc{RooStats}~\cite{Moneta:2010pm} frameworks.
The fit is performed simultaneously for all data-taking periods and in all 24 \mSD 
distribution bins. All systematic uncertainties are taken into account in the background estimation fit as described in 
Section~\ref{sec:systematic}.
The resulting background estimates in all SR regions from the background-only fit are shown for 2016, 2017, and 2018 data-taking periods in Figs.~\ref{fig:background_2016}, \ref{fig:background_2017}, and \ref{fig:background_2018}, respectively. 
The jet $\rho$ selection results in bins with high \mSD and low \pt being removed from the distribution. 
The \mSD distributions for representative \PZpr boson masses of 25, 50, and 100\GeV are also shown, 
scaled to their fitted yields in the signal-plus-background fit. 
The lower panel for each jet \pt bin shows the residual difference between data and the total background divided by the statistical uncertainty in the data in each mass bin, and the gray band represents the background uncertainty divided by the data statistical uncertainty.
No significant excesses are observed, and the results are discussed further in Section~\ref{sec:results}.

\section{Jet mass corrections from a \texorpdfstring{\ttbar}{ttbar} control region}
\label{sec:ttbar_cr}

To improve the modeling of the \PNsig selection, JMS and JMR in the simulated signal and resonant background
samples, corrections are extracted from a CR targeting $\PW\to\PQq\PAQq$ jets in \ttbar events, referred to as the \ttbar CR. 
The CR selects events where one \PW boson decays hadronically and the other decays to a muon and a neutrino. 
Events are selected online using a trigger requiring a muon with $\pt>50\GeV$.
Offline, the muon is required to pass the tight muon identification requirements~\cite{CMS:2018rym}, and 
events are required to have an AK8 jet with the same requirements described in Section~\ref{sec:selection}. 
Events must have $\ptmiss>40\GeV$, the scalar sum of the \ptmiss and the muon \pt must be greater than 200\GeV, there must 
be at least one AK4 jet passing the medium working point of the \textsc{DeepJet} \PQb tagging algorithm~\cite{CMS-DP-2023-005}, and the \PQb-tagged jet must be 
separated from the muon by $\DR(\PGm,\PQb) > 0.3$.
Finally, the \ttbar CR is divided into two subregions, passing or failing the \PNsig requirement.

Templates constructed from \ttbar and QCD simulation are used to fit the \mSD distributions in data.  
Separate templates are used for jets matched to $\PW\to\PQq\PAQq$ decays using generator-level information, which
constitute the resonant component, and jets arising from nonresonant processes, which form 
a broad, smoothly falling contribution. 
Templates corresponding to variations in the JMS and JMR are constructed using linear morphing~\cite{Baak:2014fta}, where JMS is applied additively and JMR is applied multiplicatively. 
The \mSD distributions for events passing and failing the \PNsig requirement are fitted simultaneously, 
constraining the JMS, JMR, and \PNsig selection efficiency values.
The corrections are obtained separately for each data-taking period.
A summary of the resulting corrections is shown in Table~\ref{tab:scale_factor}.
Since the corrections are derived at the \PW boson mass, the JMS correction is scaled proportionally to the resonance mass when applied to simulated resonances at other masses. 
Small differences in the JMS, JMR, and \PNsig selection efficiency values across data-taking periods arise from variations in the selection criteria and detector conditions.

\begin{table}[htbp]
\centering
\topcaption{Summary of corrections to the simulation of resonant signal and background contributions derived from the \ttbar CR.}
\label{tab:scale_factor}
\begin{scotch}{ l c c c }
Year     & \PNsig    & JMS [{\GeVns}]          & JMR             \\
\hline
2016 & $0.84 \pm 0.12$  & $-1.78 \pm 0.46$   & $1.05 \pm 0.04$ \\
2017 & $0.88 \pm 0.08$  & $-0.89 \pm 0.37$   & $0.94 \pm 0.02$ \\
2018 & $0.97 \pm 0.10$  & $-1.08 \pm 0.35$   & $1.01 \pm 0.03$ \\
\end{scotch}
\end{table}

\section{Systematic uncertainties}
\label{sec:systematic}

A number of systematic uncertainties for both the predicted signal and background processes are taken into account, and 
are included as nuisance parameters in the signal extraction procedure.  

The dominant systematic uncertainty arises from the modeling of the \gammajets background from data. This uncertainty comes from the fit to the coefficients of the transfer factor. These uncertainties have a 10--30\% effect on the extracted coupling strength limits, depending on the signal mass.

The signal and resonant background simulations are affected by the uncertainties in the \mSD shape and the 
normalization. Systematic effects affecting the predicted yields include the uncertainty in the integrated luminosity 
measurement~\cite{CMS-LUM-17-003,cmscollaboration2026precisionluminositymeasurementprotonproton}, the trigger efficiency measurement, the photon 
identification efficiency measurement~\cite{CMS:2020uim}, and the modeling of the efficiency of the \PNsig 
requirement. For the resonant backgrounds, a 10\% normalization uncertainty is assigned to their cross sections due to missing higher order corrections. The modeling of the pileup distribution, the JES, and the jet energy resolution (JER)~\cite{CMS:2016lmd} affect both the \mSD shape and the normalization in a given jet \pt bin. The uncertainties 
in the measured JMS and JMR corrections affect the shape of the \mSD distribution. The statistical uncertainty in the
yield due to the limited number of simulated events in each \pt bin is also taken into account using the 
Barlow--Beeston approach~\cite{BARLOW1993219}. Uncertainties in the measurements of the trigger efficiency 
and photon identification efficiency are correlated across all data-taking periods, the integrated luminosity uncertainty is partially correlated, 
and all other systematic uncertainties are uncorrelated. A summary of all systematic uncertainties applied to signal and 
resonant background simulation samples is shown in Table~\ref{tab:systematics}. The goodness-of-fit values obtained from the fit to data fall well within the distribution of those derived from fits to pseudo-experiments, indicating that the background-only hypothesis provides an adequate description of the data.

\begin{table}[htbp]
\centering
\topcaption{Summary of all systematic uncertainties applied to signal and resonant background simulations. The names, 
types (normalization and/or shape), and values for all data-taking periods are shown. Shape systematics uncertainties affect the shape 
of the \mSD distribution, normalization systematics uncertainties affect the yield of the \mSD distribution in a given jet 
\pt bin.}
\label{tab:systematics}
\begin{scotch}{l c c r r r}
Uncertainty    & Normalization & Shape   & 2016      & 2017      & 2018 \\
\hline
Int. luminosity     & \checkmark & \NA          & 1.2\%     & 0.82\%    & 0.84\% \\
Trigger        & \checkmark & \NA          & 5\%       & 5\%       & 5\% \\
\PGg identification        & \checkmark & \NA          & 5\%       & 5\%      & 5\% \\
\PNsig selection        & \checkmark & \NA          & 14.4\%    & 9.5\%     & 9.9\% \\
JES            & \checkmark & \checkmark & 1--10\%   & 1--5\%    & 1--3\% \\
JER            & \checkmark & \checkmark & 1--5\%    & 1--5\%    & 1\% \\
Pileup         & \checkmark & \checkmark & 3--7\%    & 2--5\%    & 1\% \\
JMS            & \NA          & \checkmark & 26\%      & 42\%      & 32\% \\
JMR            & \NA          & \checkmark & 4.2\%     & 2.3\%    & 2.7\% \\
\end{scotch}
\end{table}

\section{Results}
\label{sec:results}

The data are evaluated for the presence of localized excesses in the \mSD distribution. For each signal hypothesis, a binned 
maximum likelihood fit of the signal and background templates is performed on the \mSD distributions, 
simultaneously in the four jet \pt bins, the SR and CR, and all three data-taking periods.
The signal templates are constructed from simulation, as well as from 
interpolated mass shapes using a linear interpolation procedure~\cite{READ1999357} in order to cover a finer range of 
signal hypotheses. Systematic uncertainties are modeled in the fit as nuisance parameters that affect the shapes and 
normalizations of signal and background processes, with log-normal priors for the uncertainties affecting only the 
normalization and Gaussian priors for those affecting the shapes of distributions. 
The results of the background-only fit are shown in Figs.~\ref{fig:background_2016}--\ref{fig:background_2018} for each data-taking period and jet \pt bin. In these figures, the lower panels show residual differences between the data and the total background divided by the statistical uncertainty in the data in each mass bin, and the gray band represents the background uncertainty divided by the statistical uncertainty in the data.

\begin{figure*}[htp]
\centering
\includegraphics[width=0.95\textwidth]{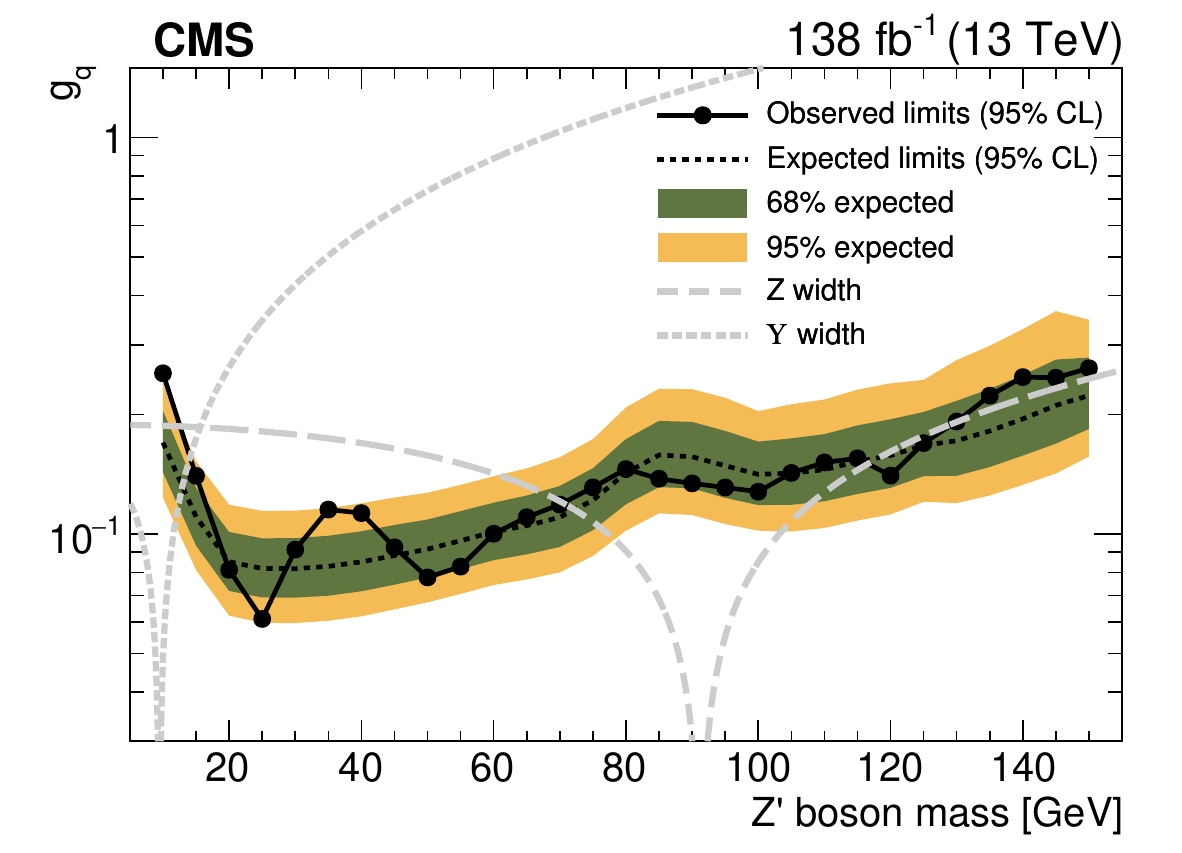}
\caption{Upper limits at 95\% \CL on the coupling strength \gq between the \PZpr boson and quarks. The \PZpr boson is assumed 
to decay to all quark flavors equally, and the branching fraction for decay to quark-antiquark pairs is assumed to be 
100\%. The observed limit is shown as a solid black line. The dashed black line and the green and yellow bands represent 
the expected limits and their variation of one and two standard deviations, respectively. Indirect constraints from \PGU meson and \PZ boson decay widths are also shown~\cite{Dobrescu_2014}.}
\label{fig:limits}
\end{figure*}

No significant excesses above the background predictions are observed. The results of the fit are used to set 95\% confidence level (\CL) upper limits on the coupling constant \gq between the \PZpr boson and quarks.
The limit setting uses a modified frequentist approach based on the \CLs criterion~\cite{CLS2,CLS1,CMS:2024onh} within the asymptotic 
approximation~\cite{Cowan:2010js}. The limit is shown in Fig.~\ref{fig:limits} as a function of the \PZpr boson mass. Coupling 
values above the solid curves are excluded at 95\% \CL. Indirect constraints from the \PGU meson and \PZ boson decay widths are also shown~\cite{Dobrescu_2014}.
The observed (expected) limits on \gq range from 0.06 to 0.26 (0.08 to 0.22) over the \PZpr boson mass range of 10 to 150\GeV, with the most stringent limit of 0.06 (0.08) at 25\GeV. 
The additional sensitivity at low masses is due to the lower \pt threshold trigger used for the 2018 data-taking period, which allows for a larger signal acceptance in the low-mass region.
At higher resonance masses, the sensitivity decreases because the decay products are not contained in the AK8 jet. 
At very low resonance masses (${<}20\GeV$), the sensitivity decreases since the decay 
products are more collimated, so the \PNET algorithm is less efficient in identifying 
two-pronged jets.
This result represents the most sensitive search in the mass range of 10 to 50\GeV for resonances decaying into quark-antiquark pairs to date.

\section{Summary}
\label{sec:summary}
A search for narrow quark-antiquark resonances in the mass range of 10 to 150\GeV has been presented. 
The search is based on proton-proton collision data at $\sqrt{s}=13\TeV$, collected with the CMS detector at the CERN LHC in 2016--2018, 
corresponding to an integrated luminosity of 138\fbinv. The analysis strategy targets a final state where an 
initial-state radiation photon recoils against the resonance. As a result, the resonance is produced with high transverse 
momentum, and the quark-antiquark decay products are reconstructed as a single large-radius jet with an internal 
two-pronged structure. The resonances are distinguished from background using a machine-learning algorithm. A portion of the data uses a trigger with a lower threshold on the photon transverse momentum, allowing the 
analysis to better probe the lower-mass resonance region. The results are interpreted in the context of a
spin-1 leptophobic \PZpr boson. Searching for this 
signature as a localized excess above the standard model background in the jet soft-drop mass spectrum reveals no 
significant excess. Upper limits at 95\% confidence level are set on the coupling strength of the \PZpr boson to quark-antiquark pairs, ranging from 0.06 to 0.26 (0.08 to 0.22 expected). This represents the most sensitive search to date in the mass range of 10 to 50\GeV for resonances decaying into quark-antiquark pairs.

\begin{acknowledgments}
We congratulate our colleagues in the CERN accelerator departments for the excellent performance of the LHC and thank the technical and administrative staffs at CERN and at other CMS institutes for their contributions to the success of the CMS effort. In addition, we gratefully acknowledge the computing centers and personnel of the Worldwide LHC Computing Grid and other centers for delivering so effectively the computing infrastructure essential to our analyses. Finally, we acknowledge the enduring support for the construction and operation of the LHC, the CMS detector, and the supporting computing infrastructure provided by the following funding agencies: SC (Armenia), BMFWF and FWF (Austria); FNRS and FWO (Belgium); CNPq, CAPES, FAPERJ, FAPERGS, and FAPESP (Brazil); MES and BNSF (Bulgaria); CERN; CAS, MoST, and NSFC (China); MINCIENCIAS (Colombia); MSES and CSF (Croatia); RIF (Cyprus); SENESCYT (Ecuador); ERC PRG and PSG, TARISTU24-TK10 and MoER TK202 (Estonia); Academy of Finland, MEC, and HIP (Finland); CEA and CNRS/IN2P3 (France); SRNSF (Georgia); BMFTR, DFG, and HGF (Germany); GSRI (Greece); MATE and NKFIH (Hungary); DAE and DST (India); IPM (Iran); SFI (Ireland); INFN (Italy); MSIT and NRF (Republic of Korea); MES (Latvia); LMTLT (Lithuania); MOE and UM (Malaysia); BUAP, CINVESTAV, CONACYT, LNS, SEP, and UASLP-FAI (Mexico); MOS (Montenegro); MBIE (New Zealand); PAEC (Pakistan); MSHE, NSC, and NAWA (Poland); FCT (Portugal);  MESTD (Serbia); MICIU/AEI and PCTI (Spain); MOSTR (Sri Lanka); Swiss Funding Agencies (Switzerland); NSTC (Taiwan); MHESI (Thailand); TUBITAK and TENMAK (T\"{u}rkiye); NASU (Ukraine); STFC (United Kingdom); DOE and NSF (USA).

\begin{sloppypar}
\setlength\emergencystretch{\hsize}
\hyphenation{Rachada-pisek} Individuals have received support from the Marie-Curie programme and the European Research Council and Horizon 2020 Grant, contract Nos.\ 675440, 724704, 752730, 758316, 765710, 824093, 101115353, 101002207, 101001205, and COST Action CA16108 (European Union); the Leventis Foundation; the Alfred P.\ Sloan Foundation; the Alexander von Humboldt Foundation; the Science Committee, project no. 22rl-037 (Armenia); the Fonds pour la Formation \`a la Recherche dans l'Industrie et dans l'Agriculture (FRIA) and Fonds voor Wetenschappelijk Onderzoek contract No. 1228724N (Belgium); the Beijing Municipal Science \& Technology Commission, No. Z191100007219010, the Fundamental Research Funds for the Central Universities, the Ministry of Science and Technology of China under Grant No. 2023YFA1605804, the Natural Science Foundation of China under Grant No. 12535004, and USTC Research Funds of the Double First-Class Initiative No.\ YD2030002017 (China); the Ministry of Education, Youth and Sports (MEYS) of the Czech Republic; the Shota Rustaveli National Science Foundation (Georgia); the Deutsche Forschungsgemeinschaft (DFG), among others, under Germany's Excellence Strategy -- EXC 2121 ``Quantum Universe" -- 390833306, and under project number 400140256 - GRK2497; the Hellenic Foundation for Research and Innovation (HFRI), Project Number 2288 (Greece); the Hungarian Academy of Sciences, the New National Excellence Program - \'UNKP, the NKFIH research grants K 131991, K 138136, K 143460, K 143477, K 147557, K 146913, K 146914, K 147048, TKP2021-NKTA-64, 2026-4.1.1-MISSZI\'{O}K-2026-00005 and 2025-1.1.5-NEMZ\_KI-2025-00004, and MATE KKP and KKPCs Research Excellence and Flagship Research Groups grants (Hungary); the Council of Science and Industrial Research, India; ICSC -- National Research Center for High Performance Computing, Big Data and Quantum Computing, FAIR -- Future Artificial Intelligence Research, and CUP I53D23001070006 (Mission 4 Component 1), funded by the NextGenerationEU program, the Italian Ministry of University and Research (MUR) under Bando PRIN 2022 -- CUP I53C24002390006, PRIN PRIMULA 2022RBYK7T (Italy); the Latvian Council of Science; the Ministry of Science and Higher Education, project no. 2022/WK/14, and the National Science Center, contracts Opus 2021/41/B/ST2/01369, 2021/43/B/ST2/01552, 2023/49/B/ST2/03273, and the NAWA contract BPN/PPO/2021/1/00011 (Poland); the Funda\c{c}\~ao para a Ci\^encia e a Tecnologia (Portugal); the National Priorities Research Program by Qatar National Research Fund;  MICIU/AEI/10.13039/501100011033, ERDF/EU, ``European Union NextGenerationEU/PRTR", projects PID2022-142604OB-C21, PID2022-139519OB-C21, PID2023-147706NB-I00, PID2023-148896NB-I00, PID2023-146983NB-I00, PID2023-147115NB-I00, PID2023-148418NB-C41, PID2023-148418NB-C42, PID2023-148418NB-C43, PID2023-148418NB-C44, PID2024-158190NB-C22, RYC2021-033305-I, RYC2024-048719-I, CNS2023-144781, CNS2024-154769 and Plan de Ciencia, Tecnolog{\'i}a e Innovaci{\'o}n de Asturias, Spain; the Chulalongkorn Academic into Its 2nd Century Project Advancement Project, the National Science, Research and Innovation Fund program IND\_FF\_68\_369\_2300\_097, and the Program Management Unit for Human Resources \& Institutional Development, Research and Innovation, grant B39G680009 (Thailand); the Eric \& Wendy Schmidt Fund for Strategic Innovation through the CERN Next Generation Triggers project under grant agreement number SIF-2023-004; the Kavli Foundation; the Nvidia Corporation; the SuperMicro Corporation; the Welch Foundation, contract C-1845; and the Weston Havens Foundation (USA).
\end{sloppypar}
\end{acknowledgments}\section*{Data availability} Release and preservation of data used by the CMS Collaboration as the basis for publications is guided by the  \href{https://doi.org/10.7483/OPENDATA.CMS.1BNU.8V1W}{CMS data preservation, re-use and open access policy}.
\bibliography{auto_generated}
\cleardoublepage \appendix\section{The CMS Collaboration \label{app:collab}}\begin{sloppypar}\hyphenpenalty=5000\widowpenalty=500\clubpenalty=5000\cmsinstitute{Yerevan Physics Institute, Yerevan, Armenia}
{\tolerance=6000
A.~Gevorgyan\cmsorcid{0000-0003-2751-9489}, A.~Hayrapetyan, V.~Makarenko\cmsorcid{0000-0002-8406-8605}, A.~Tumasyan\cmsAuthorMark{1}\cmsorcid{0009-0000-0684-6742}
\par}
\cmsinstitute{Institut f\"{u}r Hochenergiephysik, Vienna, Austria}
{\tolerance=6000
P.S.~Hussain\cmsorcid{0000-0002-4825-5278}, M.~Sonawane\cmsorcid{0000-0003-0510-7010}
\par}
\cmsinstitute{Marietta Blau Institute for Particle Physics, Vienna, Austria}
{\tolerance=6000
W.~Adam\cmsorcid{0000-0001-9099-4341}, L.~Benato\cmsorcid{0000-0001-5135-7489}, T.~Bergauer\cmsorcid{0000-0002-5786-0293}, M.~Dragicevic\cmsorcid{0000-0003-1967-6783}, S.~Gundacker\cmsorcid{0000-0003-2087-3266}, A.K.~Guven\cmsorcid{0009-0004-5670-5138}, M.~Jeitler\cmsAuthorMark{2}\cmsorcid{0000-0002-5141-9560}, N.~Krammer\cmsorcid{0000-0002-0548-0985}, A.~Li\cmsorcid{0000-0002-4547-116X}, D.~Liko\cmsorcid{0000-0002-3380-473X}, M.~Matthewman, A.~Pfeiffer\cmsorcid{0000-0001-5328-448X}, J.~Schieck\cmsAuthorMark{2}\cmsorcid{0000-0002-1058-8093}, R.~Sch\"{o}fbeck\cmsAuthorMark{2}\cmsorcid{0000-0002-2332-8784}, M.~Shooshtari\cmsorcid{0009-0004-8882-4887}, N.~Van~Den~Bossche\cmsorcid{0000-0003-2973-4991}, W.~Waltenberger\cmsorcid{0000-0002-6215-7228}, C.E.~Wulz\cmsAuthorMark{2}\cmsorcid{0000-0001-9226-5812}
% ...
\par}
$^{1}$Also at Yerevan State University, Yerevan, Armenia\\
$^{2}$Also at Technische Universit\"{a}t Wien, Vienna, Austria\\
% ...
\end{sloppypar}
%%% END EDITABLE REGION %%%
% skeleton_end
\end{document}